\documentclass[10pt,journal,twoside,letterpaper]{IEEEtran}
\usepackage[T1]{fontenc}
\usepackage{amsmath,amssymb,amsthm,cite,graphicx}
\usepackage[hidelinks]{hyperref}
\hypersetup{pdfauthor={Mustafa Kesal},
pdftitle={A Modulo-Delta Entropy Power Inequality with Shannon's EPI as Its Large-Period Limit},
pdfsubject={Preprint},
pdfkeywords={circular convolution, entropy power inequality, modular addition, heat flow}}
\newtheorem{theorem}{Theorem}
\newtheorem{corollary}[theorem]{Corollary}
\newtheorem{lemma}[theorem]{Lemma}
\newcommand{\E}{\mathbb E}
\newcommand{\T}{\mathbb T}
\newcommand{\R}{\mathbb R}
\newcommand{\Z}{\mathbb Z}
\newcommand{\dd}{\,\mathrm d}
\newcommand{\D}{\mathcal D}
\newcommand{\F}{\mathcal F}
\newcommand{\dist}{\operatorname{dist}}
\newcommand{\Var}{\operatorname{Var}}
\newcommand{\ee}{\mathrm e}
\newcommand{\ind}{\mathbf 1}
\newcommand{\Hb}{H_{\rm b}}
\newcommand{\Lc}{L_{\Delta}^{\rm c}}
\newcommand{\maxh}{h_{\max}}
\newcommand{\addm}{\mathbin{\oplus_\Delta}}
\allowdisplaybreaks[1]
\begin{document}
\title{A Modulo-$\Delta$ Entropy Power Inequality with\\
Shannon's EPI as Its Large-Period Limit}
\author{Mustafa Kesal\\[1pt]{\normalfont\normalsize\href{mailto:mkesal@gmail.com}{mkesal@gmail.com}}}
\IEEEaftertitletext{\vspace{-2\baselineskip}}
\markboth{Preprint}{Kesal, A Modulo-$\Delta$ Entropy Power Inequality}
\maketitle

\begin{abstract}
Let $X$ and $Y$ be independent random variables with densities on an interval of length $\Delta$ and finite differential entropies $h_1,h_2$. We bound the entropy of their sum modulo $\Delta$ using only $\Delta,h_1,h_2$. We stop the heat flow on the circle at a finite time and bound the spatial moments of the rearranged inputs in terms of the unknown output entropy. Solving for that entropy gives a lower bound independent of the real-line entropy power inequality (EPI). Both the bound and the infimum of the attainable output entropies converge from below to Shannon's expression as $m=\log\Delta-\max(h_1,h_2)$ tends to infinity, uniformly in the entropy difference. Letting the period grow and then removing a support restriction gives a proof of Shannon's scalar EPI without moment assumptions. We next use this corollary to bound the entropy lost in a wrap. Solving one scalar equation gives a bound at least as strong as the heat bound and within $((1+\log m)/m)^2$ nats of Shannon's expression for $m\ge1$. For equal entropies a separate argument bounds the gap to the infimum by $\log(1+4\ee^{-m})$ nats. The main results are formalized in Lean.
\end{abstract}


\section{Introduction}\label{intro}
\begin{figure}[!htb]
\centering
\includegraphics[width=.96\linewidth]{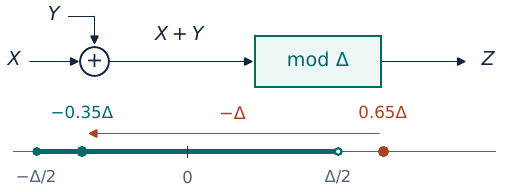}
\caption{A modulo-$\Delta$ adder. If $X=0.35\Delta$ and $Y=0.30\Delta$, the receiver observes $-0.35\Delta$. The endpoints of the highlighted interval represent the same point on the circle.}\label{fig:model}
\end{figure}

Let $\Delta>0$ and let $X,Y$ be independent random variables with densities on $I_\Delta=[-\Delta/2,\Delta/2)$. Consider the receiver in Fig.~\ref{fig:model}. It observes
\begin{equation}\label{mod}
 Z=[X+Y]_\Delta,\quad
 [v]_\Delta=v-\Delta\left\lfloor v/\Delta+1/2\right\rfloor .
\end{equation}
Write $X\addm Y$ for this modular sum. Suppose we know only the period and the finite differential entropies $h_1=h(X)$ and $h_2=h(Y)$. How small can $h(Z)$ be? We use natural logarithms and measure differential entropy relative to length. For a density $p$, finite entropy means $\int |p\log p|<\infty$, with $0\log 0=0$.

Conditioning on either input leaves a translate of the other. Hence $h(Z)\ge\maxh$, where $\maxh=\max(h_1,h_2)$. For ordinary addition, Shannon's entropy power inequality (EPI) \cite{shannon,stam,blachman} gives the stronger lower bound
\begin{equation}\label{S}
 S=S(h_1,h_2)=\tfrac12\log\big(\ee^{2h_1}+\ee^{2h_2}\big).
\end{equation}
At equal input entropies the difference $S-\maxh$ is half a bit. We ask how much of that gain survives wrapping and how the answer changes when the input entropies differ.

Even replacing $S$ by $\min\{S,\log\Delta\}$ fails. Consider two independent inputs each of density
\[
 p(v)=\Delta^{-1}\big(1+a\cos(2\pi v/\Delta)\big),\quad 0<|a|<1.
\]
As $a\to0$, their entropies tend to $\log\Delta$, so $S>\log\Delta$ for sufficiently small $|a|$. Circular convolution replaces $a$ by $a^2/2$. The sum remains nonuniform, and therefore has entropy strictly less than $\log\Delta$.

\subsection{Contribution}
Let $F_\Delta(h_1,h_2)$ be the infimum of the output entropies over all independent inputs with the specified entropies. We first construct a lower bound $L_\Delta$ by heat flow on the circle. For each admissible pair,
\begin{equation}\label{summary}
 L_\Delta\le F_\Delta<S,\qquad
 \lim_{\Delta\to\infty}L_\Delta
 =\lim_{\Delta\to\infty}F_\Delta=S,
\end{equation}
where the limits hold at fixed finite $h_1,h_2$. The strict upper bound concerns the infimum. Individual outputs can exceed $S$. For example, two independent uniforms on an interval of length $a\le\Delta/2$ centered at zero have a triangular sum of entropy $\log a+1/2>S$.

The proof of \eqref{summary} is independent of the real-line EPI. We express each rearranged input as a mixture of uniform laws on centered arcs. The entropy of the rearranged sum controls the mean squared arc lengths and hence both moments in the heat-flow estimate. Applying the circular bound to bounded real inputs and then removing the support restriction proves Shannon's scalar EPI.

With this corollary in hand, we return to the circle. A carry occurs when two centered representatives add outside the basic interval. Bounding its probability gives $\Lc\ge L_\Delta$, with strict improvement for some pairs. At $\Delta=1$ and $h_1=h_2=-2$, the gain over conditioning is less than $0.20$ nats for $L_\Delta$ and greater than $0.265$ nats for $\Lc$. At equal entropies, a separate decomposition gives an exponentially small error as the deficit grows. Figure~\ref{fig:limit} compares the bounds.

\subsection{Relation to earlier work}
The real-line EPI under the hypotheses of our corollary is known. Bobkov and Chistyakov \cite[Sec.~V]{bc} treat existence of the sum entropy and the passage by truncation. Gavalakis and Kontoyiannis \cite[Th.~5]{gk} also give the equality characterization. Our contribution here is the deduction from a finite-period inequality whose proof takes place on the circle.

On connected compact abelian groups, Gavalakis, Kontoyiannis, Sriramu and Wagner \cite{gksw} bound the gain over the larger entropy (Theorem~1.4) and over the mean (Theorem~2.10). At equal entropies both bounds can improve on conditioning when $L_\Delta=\maxh$ (Section~\ref{compare}).

Satomi's comparison with convolution on the line \cite{satomi} requires the support measures to sum to at most $\Delta$. We allow full support. An AI-attributed manuscript \cite{profile} studies the same optimization on compact Lie groups. It reports a near-uniform asymptotic, nonoptimality of heat kernels, a superadditive transform and a spectral formula (Theorems~2.1, 3.2, 4.1 and~5.1). Our entropy-matched wrapped normals establish $F_\Delta<S$ without any claim of optimality.

For a cyclic group of prime order $p$, let $M$ be the larger input entropy in nats and $K=\log p-M$. As $M,K\to\infty$, Wang \cite[Th.~1.1]{wang} obtains a half-bit gain over the mean up to a vanishing error. His proof uses the continuous EPI, rearrangement and a bound on the entropy of a carry. An unrefereed note \cite{bulk} reports the full unequal-entropy expression with lower-bound error $O(1/M+(\log K)/K)$.

To see the overlap, rescale to the unit circle and partition $[0,1)$ into $p$ equal cells. If $H_{i,p}$ is the entropy of the cell index, the histogram entropy $H_{i,p}-\log p$ tends to $h_i-\log\Delta$ by Jensen's inequality for cell averaging and lower semicontinuity of divergence under weak convergence. Add independent uniform noise on $[0,1/p)$ to the sum of the left endpoints modulo one. This histogram has entropy equal to the discrete sum entropy minus $\log p$. Its law converges weakly to the scaled circular sum, so its entropy has limsup at most $h(Z)-\log\Delta$.

Along primes, $M\to\infty$ and $K\to m=\log\Delta-\maxh$. For each fixed $m>9\log2$, the error term in Wang's (1.2), converted from bits, thus tends to $\Hb(\alpha)+\alpha\log2$, where $\alpha=4\log2/(m-\log2)$ and $\Hb$ is binary entropy in nats. Sending $m\to\infty$ next gives the equal-entropy lower limit. At unequal entropies, $S$ exceeds the mean plus half a bit by $\tfrac12\log\cosh(h_1-h_2)$. Since $S(H_{1,p},H_{2,p})-\log p\to S-\log\Delta$, the estimate reported in \cite{bulk} would give $F_\Delta\ge S-O((\log m)/m)$ for large $m$, uniformly in the entropy difference. We prove the limit directly on the circle and then obtain the smaller errors in \eqref{rate} and \eqref{splitbound}. Our proofs are independent of \cite{profile,bulk}.

We use the score method of Stam and Blachman \cite{stam,blachman}, its circular version \cite{circle} and heat flow \cite{lie,rioul}. A uniform input rules out the uncorrected EPI \cite[Sec.~7]{lie}. We stop the flow before smoothing erases the entropy gain.
\section{The finite-period bound and its limit}\label{results}
For $h_i\le\log\Delta$, put
\begin{align}
 x&=\log\Delta-h_1,\qquad y=\log\Delta-h_2,\nonumber\\
 d&=\log\Delta-S,\qquad q=Q(x)+Q(y),\label{deficits}\\
 Q(v)&=\frac{1-\ee^{-2v}}{v}\quad(v>0),\qquad Q(0)=2.\nonumber
\end{align}
The quantities $x$ and $y$ are relative entropies from the uniform law. The parameter $t>0$ below is a Gaussian variance after we scale the period to one. Define
\begin{align}
 R(t)&=\frac{\sqrt{8\pi t}\,\ee^{-1/(8t)}}{1-\ee^{-3/(8t)}},\label{R}\\
 C_\Delta(t)&=\frac{2-dq+24tR(t)}{24t+q}.\label{cost}
\end{align}
The term $R(t)$ bounds the information lost by reducing a centered normal variable modulo one.

\begin{theorem}[Modulo-$\Delta$ EPI]\label{main}
Fix $\Delta>0$ and let $X,Y$ satisfy the assumptions in Section~\ref{intro} for this period. For every $t>0$,
\begin{equation}\label{epi}
 \boxed{\ \ee^{2h(X\addm Y)}
 \ge \big(\ee^{2h_1}+\ee^{2h_2}\big)\ee^{-2C_\Delta(t)}.\ }
\end{equation}
Define
\begin{equation}\label{L}
 L_\Delta=\max\left\{\maxh,\ S-\inf_{t>0} C_\Delta(t)\right\}.
\end{equation}
For every admissible pair of finite entropies, the feasible set defining $F_\Delta$ is nonempty and \eqref{summary} holds. More precisely, for every $\varepsilon>0$ there exists $M>0$ such that
\begin{equation}\label{uniform}
 S-\varepsilon<L_\Delta\le F_\Delta<S
 \quad\text{whenever}\quad \min(x,y)\ge M.
\end{equation}
\end{theorem}

\begin{corollary}[Shannon's EPI on the real line]\label{shannon}
For independent real random variables $U,V$ with densities and finite differential entropies,
\begin{equation}\label{line}
 \boxed{\ \ee^{2h(U+V)}\ge\ee^{2h(U)}+\ee^{2h(V)}.\ }
\end{equation}
The entropy of $U+V$ is well defined, with $+\infty$ allowed. No moment assumption is required.
\end{corollary}

The convergence in \eqref{uniform} is uniform in $|h_1-h_2|$ and makes no monotonicity claim in $\Delta$. Sections~\ref{heat}--\ref{limit} prove Theorem~\ref{main}, Section~\ref{real} deduces Corollary~\ref{shannon}, and Sections~\ref{carry}--\ref{split} use it to sharpen the bound.

\begin{figure*}[!t]
\centering
\includegraphics[width=.99\textwidth]{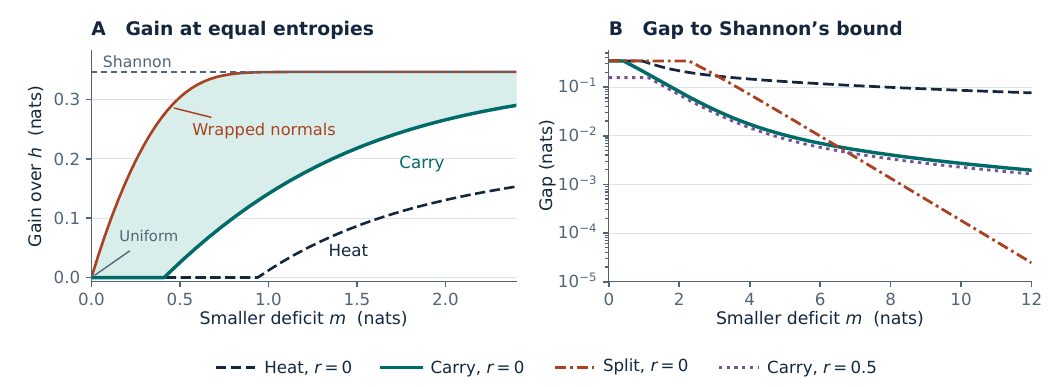}
\caption{Let $m=\log\Delta-\maxh$ and $r=|h_1-h_2|$. (A) For equal entropies $h$, the shaded region lies between the carry lower bound for $F_\Delta-h$ and the upper bound from two entropy-matched wrapped normals. The point $m=0$ corresponds to uniform inputs. (B) The vertical axis shows $S$ minus each guarantee on a logarithmic scale. Heat denotes \eqref{L}, carry denotes \eqref{newbound}, and split denotes \eqref{splitbound} combined with conditioning. The curves are numerical. Heat uses 500 logarithmically spaced times in $[0.0005,0.15]$ and $1/24$ in place of all $t>0$. Carry uses bisection.}\label{fig:limit}
\end{figure*}

\section{Stopping the heat flow at finite time}\label{heat}
Scale $X,Y$ by $1/\Delta$ and identify the resulting interval with $\T=\R/\Z$, equipped with Haar probability. Let $A,B$ denote the scaled variables and $f,g$ their densities. Thus $f(u)=\Delta p_X(\Delta u)$ on $I_1$, and likewise for $g$. Write
\[
 (f*g)(w)=\int_\T f(w-v)g(v)\dd v,\qquad
 \D(p)=\int_\T p\log p.
\]
Independence gives the density $f*g$ for the sum on $\T$. In these units
\[
 x=\D(f),\quad y=\D(g),\quad
 z=\D(f*g)=\log\Delta-h(Z).
\]
Convolution averages translates. Applying Jensen's inequality to $\Psi(v)=v\log v-v+1\ge0$ gives
\begin{equation}\label{conditioning}
 0\le z\le\min(x,y).
\end{equation}
In particular the output entropy is finite.

Let $\varphi_t$ be the centered Gaussian density of variance $t$ on $\R$, and put
\begin{equation}\label{kernel}
 K_t(u)=\sum_{j\in\Z}\varphi_t(u+j),\qquad k(t)=h(K_t).
\end{equation}
The kernel $K_t$ is a probability density on $\T$. Addition of independent Gaussian lifts gives $K_s*K_t=K_{s+t}$. For positive $\lambda,\mu$ with $\lambda+\mu=1$ write
\[
 \mathcal B(t)=k(t)-\lambda k(\lambda t)-\mu k(\mu t).
\]
We suppress the weights in $\mathcal B(t)$. Let $\dist$ denote shortest distance on $\T$ and put
\[
 M(A)=\inf_{c\in\T}\E\,\dist(A,c)^2.
\]
\begin{lemma}[Finite-time estimate]\label{moment}
For every $t>0$,
\begin{equation}\label{mb}
 \lambda x+\mu y-z\ \ge\
 \mathcal B(t)-\frac{M(A)+M(B)}{2t}.
\end{equation}
\end{lemma}
\begin{IEEEproof}
We first show that the entropy difference is nonincreasing under the coupled smoothing
\[
 p_t=f*K_{\lambda t},\quad q_t=g*K_{\mu t},\quad
 r_t=p_t*q_t=(f*g)*K_t.
\]
On any compact time interval in $(0,\infty)$ the Gaussian series and its time and space derivatives converge uniformly. Each differentiated summand is bounded on a fundamental interval by a polynomial in $|j|$ times a summable Gaussian tail. Each smoothed density is bounded away from zero there, since the corresponding kernel has a positive minimum. Thus differentiation under the integrals below is valid even for unbounded $f,g$.

For a positive smooth density $p$, set $\ell_p=p'/p$ and $J(p)=\int_\T p\ell_p^2$. The equation $\partial_t p_t=(\lambda/2)p_t''$ and periodic integration by parts give
\[
 2\frac{\dd}{\dd t}h(p_t)=-\lambda\int_\T p_t''\log p_t
 =\lambda J(p_t).
\]
The corresponding factors for $q_t,r_t$ are $\mu,1$. For independent $U_t,V_t$ of densities $p_t,q_t$, put $W_t=U_t+V_t$ on $\T$. Differentiating the convolution in either factor gives
\[
 \E[\ell_{p_t}(U_t)\mid W_t]
 =\E[\ell_{q_t}(V_t)\mid W_t]=\ell_{r_t}(W_t).
\]
The first conditional expectation, evaluated at $w$, is $(p_t'*q_t)(w)/r_t(w)$. Each score has mean zero. With
\[
 \F(t)=h(r_t)-\lambda h(p_t)-\mu h(q_t),
\]
independence and the conditional means now yield
\begin{align*}
 -2\F'(t)&=\lambda^2J(p_t)+\mu^2J(q_t)-J(r_t)\\
 &=\E\big|\lambda\ell_{p_t}(U_t)+\mu\ell_{q_t}(V_t)-\ell_{r_t}(W_t)\big|^2.
\end{align*}

As $s\downarrow0$, $u*K_s\to u$ in $L^1$ for each density $u$ on $\T$. Indeed, the norm of the difference is bounded by the $K_s$-average of $\|u(\cdot-v)-u\|_1$. Translations are continuous in $L^1$, and the kernel mass outside any neighborhood of zero vanishes. Lower semicontinuity of $\int\Psi(u)$ under $L^1$ convergence follows by choosing a subsequence realizing the lower limit, passing to an almost everywhere convergent subsequence and applying Fatou's lemma. Together with \eqref{conditioning} this gives convergence of all three entropies. Consequently
\begin{equation}\label{antitone}
 \lambda x+\mu y-z=\F(0+)\ge\F(t).
\end{equation}

It remains to compare a smoothed input with the smoothing kernel. For $u\in\T$ choose a shortest real lift. The product of the square roots of $\varphi_s(v+j+u)$ and $\varphi_s(v+j-u)$ equals $\varphi_s(v+j)\exp(-\dist(u,0)^2/(2s))$. Summing and applying Cauchy--Schwarz gives
\[
 K_s(v+u)K_s(v-u)\ge K_s(v)^2\ee^{-\dist(u,0)^2/s}.
\]
Take logarithms and integrate against $K_s(v)$. By evenness the two translated terms have equal integrals. If $P_a$ has density $K_s(\cdot-a)$, the result is
\[
 D(P_a\Vert P_c)\le\dist(a,c)^2/(2s).
\]
Let $G_s$ have density $K_s$ independently of $A$ and write $P$ for the law of $A+G_s$ on $\T$. Expanding the divergences gives
\begin{align}
 h(A+G_s)-k(s)
 &=\E D(P_A\Vert P_c)-D(P\Vert P_c)\nonumber\\
 &\le \E\,\dist(A,c)^2/(2s).\label{shift}
\end{align}
Apply \eqref{shift} at $s=\lambda t$ and $s=\mu t$ to the two inputs and optimize the centers separately. By \eqref{conditioning}, $h(r_t)\ge k(t)$. Substituting into \eqref{antitone} proves \eqref{mb}.
\end{IEEEproof}

\section{Eliminating the spatial moments}\label{rearrange}
The moments in \eqref{mb} are unknown. Simply bounding each by $1/12$, the average over all centers, leaves an error of order $1/t$. We need an estimate that improves as the input entropy deficits grow. The key is to retain the output deficit in the moment bound.

\begin{lemma}[Entropy estimate]\label{entropy}
For $t>0$ and positive weights $\lambda+\mu=1$,
\begin{equation}\label{eb}
 z\le\frac{24t\big(\lambda x+\mu y-\mathcal B(t)\big)+2}{24t+q}.
\end{equation}
\end{lemma}
\begin{IEEEproof}
Let $f^\star,g^\star$ be the symmetric decreasing rearrangements of $f,g$ about zero on $\T$. Up to null sets, their superlevel sets are centered arcs of the same measure as the original sets. Thus the rearrangements preserve the input deficits $x,y$. Write $A^\star,B^\star$ for independent variables with these densities and put $z_\star=\D(f^\star*g^\star)$.

\emph{Comparison of output entropies.}
For a measurable set $E\subset\T$ let $E^\star$ be the centered arc of length $|E|$. The circular rearrangement inequality of Baernstein \cite{baernstein}, also a case of \cite[Th.~1.1]{christ}, gives
\[
 \int_E f*g\le\int_{E^\star} f^\star*g^\star .
\]
Indeed, apply the set inequality to the two superlevel sets and $E$, then integrate over the two heights by Tonelli's theorem. Subtract $a|E|$ and take the supremum over $E$ to obtain
\[
 \int_\T(f*g-a)_+\le\int_\T(f^\star*g^\star-a)_+
 \qquad(a>0).
\]
To pass to entropy, let $n\ge1$. The function
\[
 \Phi_n(v)=(1-\log n)v-1/n+
 \int_{1/n}^n(v-a)_+\frac{\dd a}{a}
\]
equals $v\log v$ on $[1/n,n]$ and extends it by its two endpoint tangents. The functions increase to $v\log v$ on $[0,\infty)$ and are bounded below by $\Phi_1(v)=v-1\ge-1$. Integrating the previous comparison against $\dd a/a$ on the indicated interval and using equality of the masses proves
\begin{equation}\label{order}
 z\le z_\star
\end{equation}
by monotone convergence.

\emph{A mixture of uniform laws.}
For a height $v>0$ let $E_v=\{u:f^\star(u)>v\}$ and $\ell(v)=|E_v|$. Then
\[
 \int_0^\infty\ell(v)\dd v=1,\qquad
 f^\star(u)=\int_0^\infty
 \frac{\ind_{E_v}(u)}{\ell(v)}\,\ell(v)\dd v
\]
almost everywhere, with zero-length arcs omitted. Equivalently, draw a height $V$ with density $\ell(v)$ and then draw $A^\star$ uniformly on the corresponding arc, independently of $B^\star$ (Fig.~\ref{fig:arc}). Set $L=\ell(V)$. This representation gives the second moment about zero exactly,
\begin{equation}\label{arcm}
 12M(A^\star)\le12\E\,\dist(A^\star,0)^2=\E L^2.
\end{equation}

\begin{figure}[!htb]
\centering
\includegraphics[width=.86\linewidth]{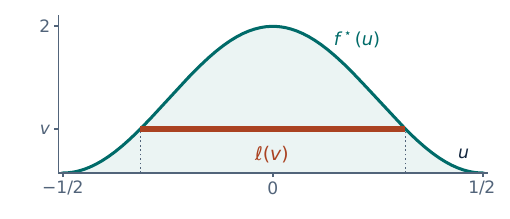}
\caption{One level in the arc mixture for $f^\star(u)=1+\cos(2\pi u)$. A height $v$ is sampled with density $\ell(v)$, the length of its highlighted arc. Conditional on this height, the moment about zero is $\ell(v)^2/12$.}\label{fig:arc}
\end{figure}

Conditional on the height, the two input entropies are $\log L$ and $-y$. By \eqref{conditioning} the conditional output deficit is at most $T=\min\{-\log L,y\}$. Jensen's inequality for $\Psi$ applied to the mixture gives
\begin{equation}\label{ET}
 z_\star\le \E T.
\end{equation}
The conditional deficits are bounded by $y$, so this step needs no integrability estimate for $-\log L$.

For $y>0$ the chord of $v\mapsto\ee^{-2v}$ on $[0,y]$ gives $\ee^{-2T}\le 1-Q(y)T$. Since $T\le-\log L$, combining \eqref{arcm} and \eqref{ET} yields
\begin{align}
 12M(A^\star)&\le\E L^2\le\E\ee^{-2T}\nonumber\\
 &\le1-Q(y)z_\star.\label{moments}
\end{align}
When $y=0$ this follows from $z_\star=0$ and $L\le1$. Interchanging the inputs proves $12M(B^\star)\le1-Q(x)z_\star$.

\emph{Solving for the deficit.}
Apply Lemma~\ref{moment} to the rearranged pair. The moment bounds give
\[
 \lambda x+\mu y-z_\star\ge
 \mathcal B(t)-\frac{2-qz_\star}{24t}.
\]
Moving the two terms containing $z_\star$ to the same side and using \eqref{order} proves \eqref{eb}.
\end{IEEEproof}

\section{The loss caused by Gaussian wrapping}\label{loss}
The remaining term $\mathcal B(t)$ is a combination of three wrapped Gaussian entropies. We bound the difference between each of these and the corresponding entropy on the line.

\begin{lemma}[Gaussian lift]\label{lift}
If $V\sim\mathcal N(0,t)$ with $t>0$, then
\begin{equation}\label{liftbound}
 0\le \tfrac12\log(2\pi\ee t)-k(t)\le R(t).
\end{equation}
\end{lemma}
\begin{IEEEproof}
Let $W=[V]_1$ and $J_0=V-W\in\Z$. Given $W=w$, the lift $w+j$ has conditional probability $\varphi_t(w+j)/K_t(w)$. Hence the loss on the left of \eqref{liftbound} is $H(J_0\mid W)$. The expectation is finite since $\log K_t$ is bounded and $\E V^2=t$. Evaluating the ratio $K_t(V)/\varphi_t(V)$ and reindexing the sum gives
\[
 H(J_0\mid W)=
 \E\log\sum_{j\in\Z}\exp\big((jV-j^2/2)/t\big).
\]
The summand at $j=0$ is one. For nonnegative $b_j$, the inequality $1+\sum b_j\le\prod(1+b_j)$ for finite sums and monotone convergence bound the loss by
\[
 \sum_{j\ne0}\E\log\left(1+\exp\big((jV-j^2/2)/t\big)\right).
\]
The terms for $j$ and $-j$ coincide. For $j>0$ substitute $v=j/2+tw/j$ in the Gaussian integral. The resulting term is
\[
 \frac{\sqrt{t}\,\ee^{-j^2/(8t)}}{j\sqrt{2\pi}}
 \int_\R\ee^{-w/2-tw^2/(2j^2)}\log(1+\ee^w)\dd w.
\]
Dropping the quadratic term in the exponent increases the integral. Integration by parts followed by $v=\ee^{w/2}$ gives
\begin{align*}
 \int_\R\ee^{-w/2}\log(1+\ee^w)\dd w
 &=2\int_\R\frac{\ee^{w/2}}{1+\ee^w}\dd w\\
 &=4\int_0^\infty\frac{\dd v}{1+v^2}=2\pi .
\end{align*}
The boundary term vanishes at both ends. Pairing the signs therefore gives the upper bound
\[
 \sqrt{8\pi t}\sum_{j=1}^\infty \frac{\ee^{-j^2/(8t)}}{j}
 \le \sqrt{8\pi t}\,\ee^{-1/(8t)}
 \sum_{i=0}^\infty\ee^{-3i/(8t)}.
\]
Here $j^2\ge1+3(j-1)$ for positive integers $j$. Summing the series proves \eqref{liftbound}, with $R$ as in \eqref{R}.
\end{IEEEproof}

\subsection{Proof of the finite-period inequality}
Choose
\[
 \lambda=\ee^{2(h_1-S)},\quad\mu=\ee^{2(h_2-S)}.
\]
Set $c=-(\lambda\log\lambda+\mu\log\mu)/2$. Then $\lambda+\mu=1$ and $\lambda x+\mu y=d+c$. Replacing each $k(s)$ in $\mathcal B(t)$ by its real Gaussian counterpart $\frac12\log(2\pi\ee s)$ gives $c$. With $\rho(s)=\frac12\log(2\pi\ee s)-k(s)$, Lemma~\ref{lift} gives
\begin{align*}
 \mathcal B(t)
 &=c-\rho(t)+\lambda\rho(\lambda t)+\mu\rho(\mu t)\\
 &\ge c-R(t).
\end{align*}
The term $c$ cancels in Lemma~\ref{entropy}, leaving
\begin{equation}\label{cancel}
 z\le\frac{24t\big(d+R(t)\big)+2}{24t+q}
    =d+C_\Delta(t).
\end{equation}
Since $z=\log\Delta-h(Z)$ and $d=\log\Delta-S$, this is exactly \eqref{epi}. The correction is positive. If $d>0$, then $d<\min(x,y)$, hence $dQ(x)<1$ and $dQ(y)<1$. If $d\le0$, positivity follows directly from \eqref{cost}. Taking the best time and including \eqref{conditioning} proves $h(Z)\ge L_\Delta$.

\section{Convergence to Shannon's expression}\label{limit}
A correction that vanishes as $\Delta$ increases gives only one side of \eqref{summary}. To show that the infimum actually approaches $S$ from below, we construct a pair of inputs at the prescribed entropies for every admissible period.

\subsection{Wrapped normals at the prescribed entropies}
Let $G_s\sim\mathcal N(0,s)$ on $\R$ and define
\[
 H_\Delta(s)=h([G_s]_\Delta)
 =\log\Delta+k(s/\Delta^2).
\]
Write $p_s$ for the wrapped density relative to length and $J(p_s)=\int_{I_\Delta}(p_s^\prime)^2/p_s$. The heat equation yields $2H_\Delta'(s)=J(p_s)$. The derivative of the periodized Gaussian series also gives
\[
 \frac{p_s'(w)}{p_s(w)}=\E[-G_s/s\mid [G_s]_\Delta=w].
\]
The law of total variance now yields
\begin{equation}\label{fisher}
 J(p_s)=\frac1s-
 \E\Var\big(G_s/s\mid [G_s]_\Delta\big)<\frac1s.
\end{equation}
The strict inequality holds because the conditional law at each residue gives positive mass to every lift. Consequently
\begin{equation}\label{ratio}
 A_\Delta(s)=\frac{\exp(2H_\Delta(s))}{s}
 \quad\text{is strictly decreasing}
\end{equation}
since its logarithmic derivative is $J(p_s)-1/s$. This ratio comparison also follows from entropy-power concavity for heat flow and the rigidity statement of Li and Li \cite[Th.~2.1]{lili}, applied to the nonconstant heat kernel on the circle at time $s/2$. Indeed, the power starts at zero, and equality of its ratios at two positive times would force linearity from zero through the later time. Equation~\eqref{fisher} gives a direct proof.

As $s\downarrow0$, $H_\Delta(s)\to-\infty$ by Lemma~\ref{lift}. For the other endpoint apply \eqref{shift} on the unit circle with a uniform input and variance $s/\Delta^2$. Its output is uniform and its second moment about zero is $1/12$. This gives
\begin{equation}\label{uniformkernel}
 0\le\log\Delta-H_\Delta(s)\le\frac{\Delta^2}{24s}.
\end{equation}
Continuity and the two endpoint limits allow us to choose $s_i>0$ with $H_\Delta(s_i)=h_i$ whenever $h_i<\log\Delta$.

Take independent wrapped normals with these parameters. Their modular sum has the same law as $[G_{s_1+s_2}]_\Delta$. As a result,
\begin{align}
 \ee^{2F_\Delta}
 &\le(s_1+s_2)A_\Delta(s_1+s_2)\nonumber\\
 &<s_1A_\Delta(s_1)+s_2A_\Delta(s_2)
 =\ee^{2S}.\label{strict}
\end{align}
If either input entropy equals $\log\Delta$, that input must be uniform and the other entropy is attainable by the preceding construction or by another uniform. Then $F_\Delta=\log\Delta<S$. This proves feasibility and the strict comparison for every admissible pair.

\subsection{The order of the limits}
For fixed $h_1,h_2$, the differences $x-d=S-h_1$ and $y-d=S-h_2$ are constant. Thus $q\to0$ and $dq\to2$ as $\Delta\to\infty$. In particular, for each fixed $t>0$,
\begin{equation}\label{orderlimits}
 \lim_{\Delta\to\infty} C_\Delta(t)=R(t),
 \qquad\lim_{t\downarrow0}R(t)=0 .
\end{equation}
For every $t>0$ we have $\liminf_{\Delta\to\infty} L_\Delta\ge S-R(t)$. Letting $t$ decrease to zero and using $L_\Delta\le F_\Delta<S$ proves \eqref{summary}. Taking $t\downarrow0$ at fixed period would leave the term $(2-dq)/q$ in \eqref{cost}.

\subsection{Uniformity over the two input entropies}
Set $m=\min(x,y)$, $r=|h_1-h_2|$ and $b=\frac12\log 2$. Conditioning gives
\begin{equation}\label{imbalance}
 0<S-L_\Delta\le S-\maxh
 =\tfrac12\log(1+\ee^{-2r})\le\tfrac12\ee^{-2r}.
\end{equation}
Choose $r_0$ so the last expression is less than $\varepsilon$ for $r>r_0$. If $r\le r_0$, then for $v=x,y$ we have $0<v-d\le r_0+b$. When $m>0$,
\[
 1-dQ(v)=\ee^{-2v}+(v-d)Q(v)
 \le \ee^{-2m}+\frac{r_0+b}{m}.
\]
Consequently
\[
 0<S-L_\Delta\le C_\Delta(t)
 \le R(t)+\frac{\ee^{-2m}+(r_0+b)/m}{12t}.
\]
First choose $t$ so that $R(t)<\varepsilon/2$, then $M>0$ large enough to make the second term less than $\varepsilon/2$ for $m\ge M$. This proves \eqref{uniform} and completes Theorem~\ref{main}.

\section{Shannon's EPI as a corollary}\label{real}
We now use Theorem~\ref{main} to prove Corollary~\ref{shannon}. The passage to the line involves two separate steps. The first removes wrapping for bounded supports. The second removes the support restriction while controlling the entropy of the sum.

\subsection{Bounded supports}
Suppose $U,V$ take values in $[-a,a]$. If $\Delta>4a$, then $U,V,U+V$ all lie in $I_\Delta$ almost surely. Their densities viewed on this interval have the same entropies as on the real line. Since $[U+V]_\Delta=U+V$, for every such $\Delta$,
\[
 h(U+V)\ge L_\Delta(h(U),h(V)).
\]
The left side is independent of $\Delta$. Taking $\Delta\to\infty$ in \eqref{summary} proves \eqref{line} for inputs of bounded support. The argument does not require the densities to be bounded.

\subsection{General input densities}
We give the truncation argument \cite[Sec.~V]{bc} for completeness. Let $f,g$ be the real densities and $p=f*g$ their ordinary convolution. We first verify that the entropy of the sum is defined. The function $\phi(v)=v\log^+ v$ on $[0,\infty)$, with $\phi(0)=0$, is convex. By Jensen and Tonelli,
\[
 \int_\R \phi(p)
 \le\int_\R\!\int_\R f(u)\phi(g(w-u))\dd u\dd w
 =\int_\R\phi(g)<\infty.
\]
Thus the negative part of $-p\log p$ is integrable. If the positive part has infinite integral, \eqref{line} holds immediately. We may therefore assume $p|\log p|\in L^1$.

For positive integers $n$ put $A_n=[-n,n]$, $a_n=\int_{A_n}f$ and $b_n=\int_{A_n}g$. For all sufficiently large $n$, both masses are at least $1/2$. Condition the inputs independently on $A_n$, obtaining
\[
 f_n=f\ind_{A_n}/a_n,\qquad g_n=g\ind_{A_n}/b_n.
\]
Since $a_n\uparrow1$ and $f\log f$ is integrable,
\[
 h(f_n)=\log a_n-\frac{1}{a_n}\int_{A_n}f\log f
 \longrightarrow h(f),
\]
and similarly for $g_n$. Write $p_n=f_n*g_n$. Monotone convergence in the convolution integral gives $a_nb_np_n\uparrow p$ almost everywhere. In particular, $p_n\to p$ and $p_n\le4p$ for all large $n$. On $\{p>0\}$ put $u_n=p_n/p$. Using $p_n\log p_n=p_n\log p+p\,u_n\log u_n$ and $|u\log u|\le16$ for $0\le u\le4$, we get
\[
 |p_n\log p_n|\le4p|\log p|+16p .
\]
This also holds where $p=0$. The right side is integrable, so $h(p_n)\to h(p)$ by dominated convergence. Applying the bounded-support result to $f_n,g_n$ and passing to the limit proves \eqref{line}.
\hfill$\square$

The role of the moment elimination is worth isolating. On bounded supports one can already use Lemmas~\ref{moment} and~\ref{lift} with the weights of Section~\ref{loss}. For $U,V\in[-a,a]$ the scaled moments sum to at most $2a^2/\Delta^2$. For $\Delta>4a$ this gives
\[
 h(U+V)\ge S-R(t)-a^2/(t\Delta^2).
\]
Taking $\Delta\to\infty$ first and $t\downarrow0$ second suffices. Lemma~\ref{entropy} is what makes the finite-period guarantee available when only the input entropies are specified.

\section{Returning to the circle}\label{carry}
We now use Corollary~\ref{shannon}. The discrete carry in a real sum measures what is lost when we see only the residue. Rearrangement is useful twice. It can only lower the output entropy, and it lets us bound the carry probability by an area calculation.

Use \eqref{deficits}, set $m=\min(x,y)$ and write $\Hb(p)=-p\log p-(1-p)\log(1-p)$. Define
\begin{align}
 Q_1(v)&=(1-\ee^{-v})/v\quad(v>0),\quad Q_1(0)=1,\nonumber\\
 P(w)&=\tfrac14(1-Q_1(x)w)(1-Q_1(y)w).\label{prod}
\end{align}

\begin{theorem}[Carry bound]\label{carrythm}
Under the assumptions of Theorem~\ref{main}, there is a unique $w\in[0,m]$ satisfying
\begin{equation}\label{fixed}
 w=\min\{m,\ d+\Hb(P(w))\}.
\end{equation}
Then
\begin{equation}\label{newbound}
 L_\Delta\le\Lc:=\log\Delta-w\le F_\Delta<S .
\end{equation}
For $m\ge1$ the error satisfies
\begin{equation}\label{rate}
 0<S-\Lc\le\left(\frac{1+\log m}{m}\right)^2 .
\end{equation}
\end{theorem}

\begin{IEEEproof}
Work on the unit circle with the independent rearranged inputs of Section~\ref{rearrange}. Add their centered representatives on the line to obtain $T$, and let $W=[T]_1$, $J=T-W$ and $p=\Pr\{J\ne0\}$. The input entropies on the line are $-x,-y$. The sum has finite entropy by the Jensen argument of Section~\ref{real} and compact support. Since $h(W)=-z_\star$, Corollary~\ref{shannon} gives
\begin{align}
 z_\star-d&\le h(T)-h(W)=H(J\mid W)\nonumber\\
 &\le\Hb(p)\le sp+\log(1+\ee^{-s}),\qquad s\in\R.\label{fold}
\end{align}
Indeed, the equality follows by partitioning the density of $T$ into its unit cells. For $W<0$ the only possible carries are $0,1$, and for $W\ge0$ they are $0,-1$. Thus $H(J\mid W)=H(\ind_{\{J\ne0\}}\mid W)\le\Hb(p)$. The last inequality follows by comparison with a Bernoulli law of odds $\ee^{-s}$.

\begin{figure}[!t]
\centering
\includegraphics[width=.88\linewidth]{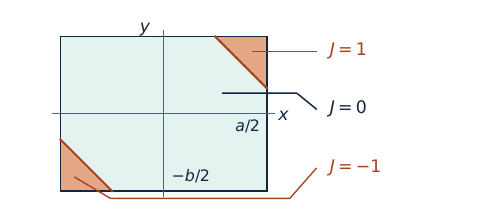}
\caption{Conditioned on arc lengths $a,b$, the two centered representatives are uniform on the rectangle. The corner triangles cut off by $x+y=\pm1/2$ are the carry events. Here $a=0.8$ and $b=0.6$.}\label{fig:fold}
\end{figure}

Let $L,U$ be the independent lengths in the two arc mixtures. The two corner triangles in Fig.~\ref{fig:fold} have legs of length $(a+b-1)_+/2$. Thus
\begin{equation}\label{triangles}
 \Pr\{J\ne0\mid L=a,U=b\}
 =\frac{(a+b-1)_+^2}{4ab}\le\frac{ab}{4},
\end{equation}
since $a+b-1\le ab$ for $0<a,b\le1$. Use the chord of $\ee^{-v}$ in place of $\ee^{-2v}$ in \eqref{moments}. This gives
\[
 \E L\le1-Q_1(y)z_\star,\qquad
 \E U\le1-Q_1(x)z_\star.
\]
Independence gives $p\le\E L\,\E U/4\le P(z_\star)$. On $[0,m]$ both factors in \eqref{prod} are positive and nonincreasing. Thus $0<P\le1/4$. Since $z\le z_\star\le m$, \eqref{fold} implies
\begin{equation}\label{tangent}
 z-d\le sP(z)+\log(1+\ee^{-s}),\qquad s\ge0 .
\end{equation}
Taking $s=\log((1-P(z))/P(z))$ yields $z\le d+\Hb(P(z))$.

The function $v\mapsto d+\Hb(P(v))$ is continuous and nonincreasing on $[0,m]$. It is nonnegative at zero by feasibility and the inequality just proved. If its value at $m$ is at least $m$, take $w=m$. Otherwise bisection finds the unique intersection with the diagonal. In either case every attainable $z$ satisfies $z\le w$, proving $\Lc\le F_\Delta$.

To compare with the heat bound, note that $w$ satisfies \eqref{tangent} in place of $z$ by \eqref{fixed} and the Bernoulli comparison. For $v=x,y$, convexity of the square on the chord between $1$ and $\ee^{-v}$ gives
\[
 (1-Q_1(v)w)^2\le 1-Q(v)w .
\]
The case $v=0$ follows from $w=0$. Applying $2ab\le a^2+b^2$ to the two factors in \eqref{prod} gives $P(w)\le(2-qw)/8$. Set $s=1/(3t)$ in \eqref{tangent} and solve for $w$. We obtain
\begin{align}
 \Lc&\ge S-\frac{2-dq+24tR_{\rm c}(t)}{24t+q},\label{improved}\\
 R_{\rm c}(t)&=\log(1+\ee^{-1/(3t)})<R(t).\nonumber
\end{align}
Indeed $\log(1+u)\le u$ for $u\ge0$ and
$8\pi t\exp(5/(12t))\ge8\pi t+10\pi/3>1$.
Taking the supremum over $t$ and using $w\le m$ proves \eqref{newbound}.

For \eqref{rate}, suppose $m\ge1$ and set $r=|h_1-h_2|$. When $r\ge\log m$, \eqref{imbalance} bounds the gap by $1/(2m^2)$. Otherwise $x,y$ in increasing order are $m,m+r$. Since $w-d=S-\Lc>0$ and $m-d\le(\log2)/2$, we have $m-w<1$. For $v=x,y$,
\[
 1-Q_1(v)w=\frac{v-w+w\ee^{-v}}{v}
 \le\frac{1+v-w}{m}.
\]
Thus $P(w)\le (2+\log m)/(2m^2)$. In \eqref{tangent} for $w$, take $s=2\log m$ and use $\log(1+m^{-2})\le m^{-2}$. This proves \eqref{rate}.
\end{IEEEproof}

\section{An exponential estimate at equal entropies}\label{split}
For equal input entropies the following argument gives a smaller error at sufficiently large deficits. It separates each rearranged density into a part supported on a half-period and a part bounded by twice the uniform density.

\begin{theorem}[Equal entropies]\label{splitthm}
For $h_1=h_2=h$ and $m=\log\Delta-h\ge0$,
\begin{equation}\label{splitbound}
 0<S-F_\Delta(h,h)\le\log(1+4\ee^{-m}).
\end{equation}
\end{theorem}
\begin{IEEEproof}
Let $W$ again denote the circular sum of independent inputs with densities $f^\star,g^\star$ on the unit circle. Use a nonincreasing radial representative of $f^\star$ and let $c$ be its value at radius $1/4$. Let $p$ be the mass of $\min(f^\star,c)$. We have $p\ge c/2$ since $f^\star\ge c$ almost everywhere on the central half. Define the components below whenever their denominators are positive, writing
\[
 f^\star=(1-p)n_1+p\,v_1,
\quad
 n_1=\frac{(f^\star-c)_+}{1-p},
\quad
 v_1=\frac{\min(f^\star,c)}p .
\]
Components of zero mass may be assigned the uniform density on the central half. Thus $n_1$ is supported there and $v_1\le2$. The same decomposition of $g^\star$ gives $n_2,v_2$ with broad component mass $q$. Every positive-mass component has finite entropy by domination by a constant times the original rearranged density.

Put $N_i=h(n_i)$, $V_i=h(v_i)$ and $b=(\log2)/2$. The mixture entropy inequality gives
\begin{align*}
 (1-p)N_1+pV_1&\ge -m-\Hb(p),\\
 (1-q)N_2+qV_2&\ge -m-\Hb(q).
\end{align*}
For example, the first inequality follows by bounding the mutual information with the component label by $\Hb(p)$. Independently sample the two labels. For the narrow pair there is no wrapping almost surely, so Corollary~\ref{shannon} and the arithmetic-geometric mean inequality give a lower bound $(N_1+N_2)/2+b$. For each mixed pair use the entropy of the broad input. For the two broad inputs use their mean. Conditioning on both labels and writing $a=1-p$, $c'=1-q$ yields
\begin{align*}
 2h(W)&\ge ac'(N_1+N_2+2b)\\
 &\quad+2pc' V_1+2aq V_2+pq(V_1+V_2).
\end{align*}
Multiply the first mixture inequality by $c'$ and the second by $a$. Substitution gives
\begin{align*}
 2h(W)&\ge -(a+c')m+2ac'b+pV_1+qV_2\\
 &\quad-c'\Hb(p)-a\Hb(q).
\end{align*}
Use $V_i\ge-\log2$, $ac'\ge1-p-q$ and $\Hb\ge0$. With $(p_1,p_2)=(p,q)$ and $h(Z)\ge\log\Delta+h(W)$ this gives
\[
 h(Z)-S\ge\tfrac12\sum_{i=1}^2
 \left[p_i(m-2\log2)-\Hb(p_i)\right].
\]
Each summand is at least $-\log(1+4\ee^{-m})$ by the Bernoulli comparison in \eqref{fold}, valid also for negative slopes. Take the infimum and use \eqref{summary}.
\end{IEEEproof}

\section{Comparison on the circle}\label{compare}
In the normalization of \cite{gksw}, the input entropies are $-x,-y$ and the output entropy is $-z$. The gain over the larger input is $\min(x,y)-z$, while the gain over the mean is $(x+y)/2-z$.

For $h_1=h_2=h$, both gains coincide. Write $x=y=u$ and $b=(\log2)/2$. By \eqref{cost} and \eqref{L}, Theorem~\ref{main} guarantees
\begin{equation}\label{gain}
 L_\Delta-\maxh
 =\max\left\{0,\sup_{t>0}
 \frac{24t\big(b-R(t)\big)-2\ee^{-2u}}{24t+2Q(u)}\right\}.
\end{equation}
Theorem~1.4 of \cite{gksw} guarantees the gain
\begin{align}
 G_1(u)&=u\min\left\{\tfrac14,\frac{(1-\eta)^2}{8+16\eta/s}\right\},\label{g1}\\
 s&=\ee^{-6u-2},\qquad \eta=\left(\frac{\sin(\pi s)}{\pi s}\right)^2.\nonumber
\end{align}
For the second comparison put $v=\min\{u,1/8\}$. Equation (31) in their Theorem~2.10 then gives
\[
 G_2(u)=\frac{v^5-4v^6}{16+8v^4}.
\]
Applying the bound after (37) of \cite{gksw} to $X,-Y$ gives
\[
 G_3(u)=\min\left\{0.003,\sup_{C\ge4}
 \frac{u/2-(4/C)\log(\ee C/2)}{2C+4}\right\}.
\]
For each $C$, (35) and (37) of \cite{gksw} give the fraction above with $\min\{\log2,u/2\}$ replacing $u/2$. For $u\le2\log2$ optimize over $C$. For $u\ge2\log2$ use $C=32$.

\subsection{Large deficits}
At $u=2$, $G_2(2)=1/1048704$ and $G_1(2)<0.003$ since $s=\ee^{-14}$ and $1-\eta\le\pi^2s^2/3$. Also $G_3(2)=0.003$ since $(\log2-\log(16\ee)/8)/68>0.003$. Even without the cap, both fractions in (37) of \cite{gksw} are at most $u/24=1/12$ since $2C+4\ge12$. In \eqref{gain}, $t=1/24$ gives more than $0.13$ by $R(1/24)<0.0513$, $\ee^{-4}<0.0184$ and $b>0.3465$.

The improvement from \eqref{newbound} can be certified without numerically optimizing either formula. At $u=2$,
\begin{equation}\label{gap2}
 0.13<L_\Delta-h<0.20,\qquad \Lc-h>0.265 .
\end{equation}
For the upper estimate use $b<0.35$. On the three ranges separated by $1/17$ and $1/12$, the bounds $R(t)\ge0,0.1,0.2$, respectively, give
$24t(b-0.195-R(t))\le0.22$.
Indeed $R(t)\ge\sqrt{24t}\exp(-1/(8t))$, an increasing lower bound. Since $\ee^{-4}\ge0.016$, we have
$0.22<2\ee^{-4}+0.195(1-\ee^{-4})$. Thus \eqref{gain} is at most $0.195$. For the carry estimate, if the gain were at most $0.265$, we would have $w\ge1.735$. Then $Q_1(2)\ge0.432$ gives $4P(w)\le0.25048^2$. But \eqref{tangent} at $s=4$ would give
\[
 b-0.265\le w-d\le0.25048^2+0.0184,
\]
contrary to $b>0.3465$. The grid in Fig.~\ref{fig:limit} and bisection give gains of approximately $0.131$ and $0.266$ nats, respectively. The strict inequalities in \eqref{gap2} hold independently of the grid.

As $u\to\infty$, \eqref{gain} tends to $b$. Here $G_1$ tends to zero, $G_2$ is eventually constant and $G_3$ is bounded by its cap. The comparison concerns the three specified formulas.

\subsection{Small and intermediate deficits}
For $0<u\le\log2$, \eqref{gain} is zero whereas $G_1(u)$ and $G_2(u)$ are strictly positive. More generally, $L_\Delta=\maxh$ whenever $m=\min(x,y)\le\log2$. Indeed $Q$ is nonincreasing, so $mq\le 2mQ(m)$. By \eqref{cost},
\[
 S-C_\Delta(t)-\maxh
 =\frac{24t(S-\maxh-R(t))-2+mq}{24t+q}.
\]
Here $2-mq\ge2\ee^{-2m}\ge1/2$ and $S-\maxh\le b$. It suffices to show
\[
 24t\big(b-R(t)\big)\le1/2\qquad(t>0).
\]
Use $b<7/20$ and $R(t)\ge\sqrt{24t}\exp(-1/(8t))$. The latter lower bound is increasing and exceeds $1/10$, $1/5$ and $7/20$ at $1/17$, $1/12$ and $1/8$, respectively. Splitting the positive time axis at these three points bounds the left side by $24(7/20)/17$, $24(1/4)/12$, $24(3/20)/8$ and zero on the successive intervals. Thus optimizing $t$ cannot give a positive gain in this range. For equal entropies one may take the largest of the carry bound, $S-\log(1+4\ee^{-u})$ and the three values $h+G_i(u)$.

\section{Formal verification and conclusion}\label{formal}
The Lean~4 proofs start from probability densities with integrable $p\log p$, derive the sum law under independence and implement \eqref{mod} with the floor function. The Appendix derives the set comparison from Pollard's inequality in the form of \cite[Th.~1.1]{tao}. Section~\ref{rearrange} passes to densities.

Table~\ref{tab:lean} lists the main statements. Corollary~\ref{shannon} uses Theorem~\ref{main} via truncation. Theorems~\ref{carrythm} and~\ref{splitthm} use the bounded-support case of Corollary~\ref{shannon}. Lean proves the affine bound in \eqref{fold} by lifting a bounded entropy test to the two possible representatives with weights proportional to $1$ and $\ee^{-s}$.

The ancillary files contain all 82 source modules and their build and replay logs. Separate Lean checks restate the bounds for random variables and verify \eqref{gap2} for every period. The plots and literature attributions are outside these checks.

Our bounds leave the exact infimum and its minimizers undetermined in general. We make no claim of sharpness for \eqref{rate} or \eqref{splitbound}.

\appendix[The rearrangement comparison on the circle]
To prove the set comparison used in \eqref{order}, let $A,B,E\subset\T$ be measurable with lengths $a,b,e$, where $a\ge b$. Write $r=\ind_A*\ind_B$ and fix
\[
 t_0=\max(0,a+b-1),\qquad t_0\le t\le b.
\]
The continuous Pollard inequality \cite{tao} in this range is
\begin{equation}\label{poll}
 P_t(A,B):=\int_\T\min(r,t)\ge t(a+b-t).
\end{equation}
We give a translation argument for completeness. The overlap $|A\cap(B+v)|$ is continuous in $v$ by $L^1$ continuity of translations and has average $ab$ by Fubini's theorem. Connectedness gives a translate with overlap exactly $c=ab$. Translating $B$ preserves $P_t$. For the proof of \eqref{poll} alone, replace $B$ by this translate and redefine $r$ accordingly.

Put $I=A\cap B$, $U=A\cup B$, $D=A\setminus B$ and $F=B\setminus A$. By commutativity,
\[
 r=\ind_U*\ind_I+\ind_D*\ind_F.
\]
If $c\ge t$, discard the second term. The pair $(U,I)$ has lengths $a+b-c,c$, so the target on the right of \eqref{poll} is unchanged. If $c<t$, the first summand is at most $c$ pointwise. Keeping it in full and clipping the second at $t-c$ gives
\[
 P_t(A,B)\ge (a+b-c)c+P_{t-c}(D,F).
\]
The new lengths are $a-c,b-c$, and
\[
 (a+b-c)c+(t-c)(a+b-c-t)=t(a+b-t).
\]
In both cases the new parameter satisfies the required range and any error in the next lower bound transfers unchanged.

Fix $\varepsilon>0$. If $t\le\varepsilon$, the target is at most $\varepsilon$. If $b-t\le\varepsilon$ and $b>0$, use $\min(r,t)\ge tr/b$ to get $P_t\ge ta$, within $t(b-t)\le\varepsilon$ of the target. Otherwise $a\ge b>\varepsilon$ and $1-a\ge b-t>\varepsilon$. The smaller length decreases by $b(1-a)$ in the first step or $ab$ in the second. Each decrease exceeds $\varepsilon^2$, so finitely many steps suffice. Sending $\varepsilon$ to zero proves \eqref{poll}.

Return to the original sets $A,B,E$ and convolution $r$. Since $\int_\T r=ab$, we obtain
\[
 \int_E r\le et+\int_\T(r-t)_+
 \le et+ab-t(a+b-t).
\]
For centered arcs of lengths $a,b$ the convolution is
\[
 r_\star(w)=\max\{t_0,\min\{b,(a+b)/2-\dist(w,0)\}\}.
\]
This follows by measuring their intersection at displacement $w$, including any overlap across the endpoints of the cell. Its superlevel sets have length one below $t_0$ and length $a+b-2v$ for $t_0<v<b$. Thus
\[
 \int_\T\min(r_\star,t)=t_0+\int_{t_0}^t(a+b-2v)\dd v
 =t(a+b-t),
\]
since $t_0(a+b-1-t_0)=0$. Choose
\[
 t=\max\{t_0,\min\{b,(a+b-e)/2\}\}.
\]
Then $\{r_\star>t\}\subset E^\star\subset\{r_\star\ge t\}$ up to null sets. Thus both upper estimates are equalities for the centered arcs, proving $\int_E r\le\int_{E^\star}r_\star$.

\begin{table}[!t]
\caption{Main Lean declarations in the namespace \texttt{CircularEPI}}\label{tab:lean}
\centering
\renewcommand{\arraystretch}{1.18}
\footnotesize
\begin{tabular*}{\linewidth}{@{\extracolsep{\fill}}ll@{}}
\hline
Statement & Declaration\\
\hline
Density version of \eqref{epi} & \texttt{circular\_power}\\
Interval model \eqref{mod} and \eqref{epi} & \texttt{period\_interval}\\
Feasibility & \texttt{attainable\_strict}\\
Interval realization & \texttt{attainable\_interval\_iff}\\
General input space & \texttt{attainable\_of\_interval}\\
Strict comparison \eqref{summary} & \texttt{circular\_envelope}\\
Fixed-entropy limits & \texttt{circular\_limits}\\
Uniform limit \eqref{uniform} & \texttt{circular\_uniform\_limit}\\
Shannon's EPI \eqref{line} & \texttt{shannon\_from\_circle\_power}\\
Carry inequality \eqref{tangent} & \texttt{carry\_interval}\\
Bounds \eqref{newbound} and \eqref{rate} & \texttt{carry\_envelope}\\
Equal entropies \eqref{splitbound} & \texttt{split\_envelope}\\
Heat gains \eqref{gap2} & \texttt{gain\_at\_two}, \texttt{heat\_example}\\
Carry gain \eqref{gap2} & \texttt{carryCut.data}, \texttt{carry\_example}\\
\hline
\end{tabular*}
\end{table}

\section*{Acknowledgment}
Motivated by earlier joint work with U.~Erez on the causal dirty-paper channel \cite{ke}, the author formulated the problem of bounding the entropy of a sum modulo $\Delta$ at prescribed input entropies. The objective was to derive Shannon's EPI as a corollary of a finite-period bound that approaches Shannon's expression from below as $\Delta\to\infty$. In studying circular convolution through Fourier coefficients, the author proposed the cosine family used in Section~\ref{intro} to rule out $\min\{S,\log\Delta\}$ as a lower bound. He chose the equal-entropy case in Fig.~\ref{fig:limit}(A) to quantify how much of the half-bit gain survives modular addition.

The author used OpenAI's ChatGPT (Codex) extensively to develop and check the mathematical arguments, prepare the Lean formalization, review the literature, and draft and revise the manuscript and figures.

\end{document}